\documentclass[%
 preprint, floatfix, superscriptaddress,
 amsmath,amssymb,
 aps, physrev,
reprint
]{revtex4-2}

\usepackage{graphicx}
\usepackage{booktabs}
\usepackage{siunitx}
\usepackage{dcolumn}
\usepackage{bm}
\begin{document}

\preprint{APS/123-QED}

\title{First Observation of Acoustic Saturation in a Midair Ultrasonic Phased Array}%

\author{Koki Nagakura}
\affiliation{Graduate School of Comprehensive Human Sciences, University of Tsukuba, Tsukuba, Ibaraki 305-8550, Japan}
\author{Takayuki Hoshi}
\affiliation{Pixie Dust Technologies, Inc., Chuo-ku, Tokyo 104-0028, Japan}
\author{Yusuke Koroyasu}
\affiliation{Graduate School of Comprehensive Human Sciences, University of Tsukuba, Tsukuba, Ibaraki 305-8550, Japan}
\author{Hisato Onodera}
\affiliation{Graduate School of Comprehensive Human Sciences, University of Tsukuba, Tsukuba, Ibaraki 305-8550, Japan}
\author{Soma Mochizuki}
\affiliation{Graduate School of Comprehensive Human Sciences, University of Tsukuba, Tsukuba, Ibaraki 305-8550, Japan}
\author{Kazushi Nakamura}
\affiliation{Graduate School of Comprehensive Human Sciences, University of Tsukuba, Tsukuba, Ibaraki 305-8550, Japan}
\author{Riku Kurokawa}
\affiliation{School of Informatics, College of Media Arts, Science and Technology, University of Tsukuba, Tsukuba, Ibaraki 305-8550, Japan}
\author{Christopher Stone}
\affiliation{School of Electrical, Electronic and Mechanical Engineering, University of Bristol, Bristol BS8 1TR, United Kingdom}
\author{Yoichi Ochiai}
\affiliation{Pixie Dust Technologies, Inc., Chuo-ku, Tokyo 104-0028, Japan}
\affiliation{R\&D Center for Digital Nature, University of Tsukuba, Tsukuba, Ibaraki 305-8550, Japan}
\affiliation{Institute of Library, Information and Media Science, University of Tsukuba, Tsukuba, Ibaraki 305-8550, Japan}
\affiliation{Tsukuba Institute for Advanced Research (TIAR), University of Tsukuba, Tsukuba, Ibaraki 305-8577, Japan}
\author{Ryuji Hirayama}
\affiliation{Department of Computer Science, University College London, 169 Euston Road, London NW1 2AE, United Kingdom}
\affiliation{Acoustofab Ltd, The QMB Innovation Centre, 42 New Road, London E1 2AX, United Kingdom}
\author{Sriram Subramanian}
\affiliation{Department of Computer Science, University College London, 169 Euston Road, London NW1 2AE, United Kingdom}
\affiliation{Acoustofab Ltd, The QMB Innovation Centre, 42 New Road, London E1 2AX, United Kingdom}
\author{Diego Martinez Plasencia}
\affiliation{Department of Computer Science, University College London, 169 Euston Road, London NW1 2AE, United Kingdom}
\affiliation{Acoustofab Ltd, The QMB Innovation Centre, 42 New Road, London E1 2AX, United Kingdom}
\author{Tatsuki Fushimi}
\email{Contact author: tfushimi@slis.tsukuba.ac.jp}
\affiliation{R\&D Center for Digital Nature, University of Tsukuba, Tsukuba, Ibaraki 305-8550, Japan}
\affiliation{Institute of Library, Information and Media Science, University of Tsukuba, Tsukuba, Ibaraki 305-8550, Japan}
\affiliation{Tsukuba Institute for Advanced Research (TIAR), University of Tsukuba, Tsukuba, Ibaraki 305-8577, Japan}

\date{\today}

\begin{abstract}
Ultrasonic phased arrays manipulate matter in midair, and their utility depends on the pressure they can reach. Nonlinear propagation limits this pressure, yet acoustic saturation has never been observed for midair phased arrays. Using a 6400-element, 1.02\,kW, 40\,kHz array focusing at 285\,mm and an optical fiber microphone, we observe saturation of the fundamental-frequency pressure at the focus from 15\,V up at 181.6\,dB (24.0\,kPa RMS), the highest measured in midair. This saturation pressure lies 0.153\,dB below that predicted by a model with air absorption adapted to the array geometry.
\end{abstract}

\maketitle


\textit{Introduction}---Ultrasonic phased arrays have turned sound into a programmable tool for acting on matter in midair. Driving many small transducers with individually controlled phases lets a focus, a standing wave or a more complex trap be formed at an arbitrary position and moved in real time. Soon after phased arrays were shown to levitate and transport millimeter-sized particles in three dimensions~\cite{Ochiai2014,Seah2014}, holographic phase optimization made it possible to trap and manipulate objects with a single-sided emitter~\cite{Marzo2015}, and most recently to levitate particles in the high-pressure core of a Bessel beam~\cite{Koroyasu2026}. These capabilities now support a broad range of applications, including contactless handling of droplets~\cite{Andrade2018,Koroyasu2023}, volumetric displays~\cite{Ochiai2014a,Hirayama2019,Fushimi2019a}, midair haptic feedback~\cite{Hoshi2010,Long2014}, directional audio~\cite{Hirayama2019, Ochiai2017} and, through the air flow driven by acoustic streaming~\cite{Hasegawa2017,Stone2026}, odor presentation~\cite{Hasegawa2018} and fog displays~\cite{Norasikin2019}.

\begin{table*}[t]
  \centering
  \caption{Highest focal pressures measured in air, as reported by each study. $F$ is the focal distance. For this work, $p$ is the RMS pressure of the fundamental at the focus; the sensors and definitions of the other studies are compared in Sec.~S1 in Ref.~\cite{SM}. SPL re \SI{20}{\micro\pascal}. Values marked $^\dagger$ were read from published figures.}
  \label{tab:record_pressure}
  \begin{tabular}{llccccc}
    \toprule
    Work & Source & $f$ (kHz) & $F$ (mm) & Sensor & $p$ (kPa) & SPL (dB) \\
    \midrule
    Ito 2015~\cite{Ito2015}         & Plate + paraboloid & 20 & 140 & Condenser$^\ast$ & 15  & 178 \\
    Suzuki et al.\ 2021~\cite{Suzuki2021} & Array, 2241 el.        & 40 & 150 & Condenser$^\ddagger$        & $\approx$15$^\dagger$  & $\approx$177.5$^\dagger$ \\
    Hoshi \& Ooka 2022~\cite{Hoshi2022}  & Array, 271 el.          & 40 & 100 & Optical fiber    & 7.9 & 172 \\
    Malkin et al.\ 2023~\cite{Malkin2023} & Array, 256 el.  & 40 & 50--500 & Condenser & $\approx$3.6$^\dagger$ & $\approx$165$^\dagger$ \\
    \midrule
    \textbf{This work}              & \textbf{Array, 6400 el.}     & \textbf{40} & \textbf{285} & \textbf{Optical fiber} & \textbf{24.0} & \textbf{181.6} \\
    \bottomrule
  \end{tabular}

  \smallskip
  \footnotesize $^\ast$GRAS 40DP, rated upper limit 178\,dB; the reported value is at this limit.\\
  $^\ddagger$B\&K 4138 with a silicone cover, rated upper limit 168\,dB.
\end{table*}
\begin{figure}[b!]
  \centering
  \includegraphics[width=8.6cm]{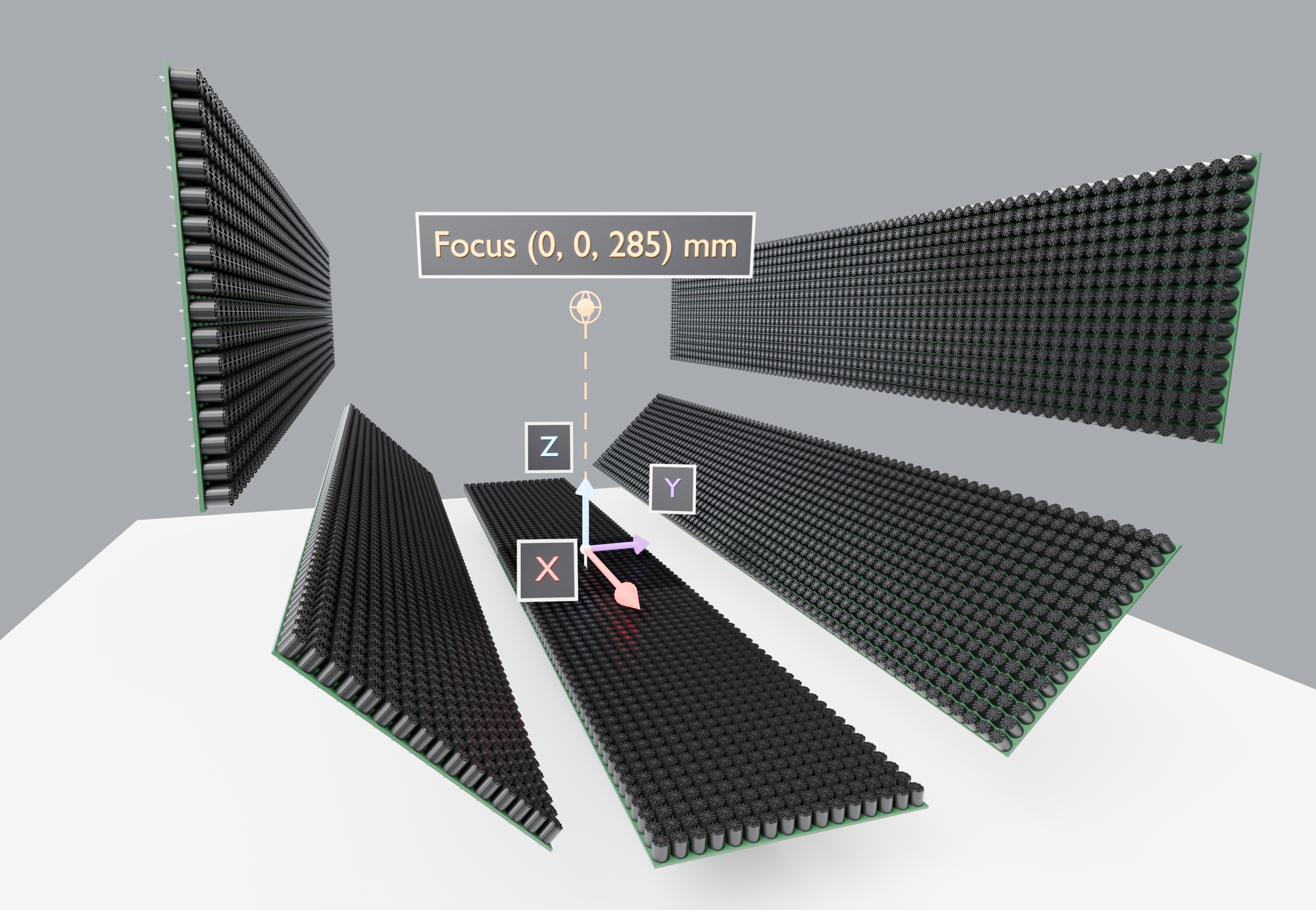}
  \caption{Overview of the 6400-element ultrasonic phased array. Twenty-five boards of $16\times16$ transducers form a trough consisting of a flat floor row, two slope rows tilted by $\pm45^\circ$ and two vertical side-wall rows. The marker indicates the focus at $(0,0,285)$\,mm.}
  \label{fig:overview}
\end{figure}
Across all of these applications, what an array can do is set largely by the sound pressure it can deliver. The acoustic radiation force that levitates, moves, and presses on objects scales with pressure; the peak pressure determines the maximum levitated mass, the maximum manipulation speed (and with it the size and refresh rate of volumetric displays~\cite{fushimi2020ultimate}), and the maximum haptic force. The field has therefore pushed toward more powerful sources, and Table~\ref{tab:record_pressure} lists the highest focal pressures previously measured in air. The highest is about 15\,kPa (178\,dB)~\cite{Ito2015,Suzuki2021}. Because a phased array focuses the output of many small, inexpensive transducers at one point, its focal pressure can be raised simply by adding more transducers~\cite{Morris2019}.

Nonlinear propagation, however, limits the focal pressure that a given array can reach. At high amplitudes, nonlinear propagation transfers energy into harmonics and forms shocks that dissipate it, and beyond a certain drive level the focal pressure stops increasing at a saturation pressure~\cite{Duck1999}. Acoustic saturation has been observed in gases, liquids and solids: in air for plane waves in a tube at 0.5--4\,kHz~\cite{Webster1977} and for spherical waves from a 20.4\,kHz vibrating plate~\cite{GallegoJuarez1983}, in water for a 454\,kHz piston~\cite{Shooter1974}, and in liquid and solid helium at 10\,MHz~\cite{Hikata1980}. Yet acoustic saturation has never been observed for a phased array in midair. 

Here we report, for the first time, the observation of acoustic saturation of an ultrasonic phased array in midair. We built a 6400-element, 40\,kHz array from 25 boards arranged as a trough focusing at 285\,mm (Fig.~\ref{fig:overview}), and measured its focal pressure with an optical fiber microphone. As the supply voltage increased, the focal pressure leveled off from 15\,V upward, reaching $24.0\pm0.5$\,kPa RMS (181.6\,dB), while the electrical input power and the output of single transducers kept rising. It is, to our knowledge, the highest focal pressure measured to date, with an amplitude of about a third of atmospheric pressure. Meanwhile, the harmonics up to the 20th rose from 52.7\,\% to 115\,\% of the fundamental between 6 and 18\,V, indicating that the additional drive energy was converted into harmonics and dissipated. By adapting the focused-source model of acoustic saturation to the array's geometry, we show that this plateau lies 0.153\,dB below the predicted saturation pressure with air absorption (181.7\,dB). The observed saturation therefore limits the fundamental-frequency pressure that a 40\,kHz phased array can deliver in midair at this geometry and focal distance.

\textit{Methods}---We measured the focal pressure of the 6400-element array as a function of the supply voltage, mapped the focal spot with linear stages, and measured the output of single transducers driven alone. The focal pressure exceeds the safe range of condenser microphones (Sec.~S1 in Ref.~\cite{SM}), and the focal measurements were made with an optical fiber microphone (OF-MC-01, Pixie Dust Technologies). A 1/8-inch condenser microphone (4138-A-015, Br\"uel \& Kj\ae r; hereafter the B\&K) was used for the per-element phase calibration and for the single-transducer measurements. Unless stated otherwise, pressures are RMS values of the 40\,kHz fundamental, and sound pressure levels (SPL) are given in dB re 20\,\textmu Pa. The raw data and the analysis code are available in Ref.~\cite{OpenData2026}.

The array consists of 25 boards of $16\times16$ transducers (MA40S4S, Murata; 40\,kHz, 10\,mm diameter) on a 10.5\,mm pitch, 6400 transducers in total (Fig.~\ref{fig:overview}). The boards are arranged in five rows of five that form a trough facing the focus at $(0,0,285)$\,mm (Sec.~S3 and Table~S1 in Ref.~\cite{SM}). The boards are driven by the OpenMPD platform~\cite{montano2023openmpd}, at full amplitude in all measurements, with the phase of each element set by its path length to the focus (Sec.~S4 in Ref.~\cite{SM}). We calibrated 6400 elements individually with the B\&K at the focus (Sec.~S5 in Ref.~\cite{SM}). 

The optical fiber microphone detects sound through the change in the refractive index of air at the cleaved tip of a single-mode fiber~\cite{Hoshi2022ICA} (Sec.~S2 in Ref.~\cite{SM}). The sound pressure $p$ compresses the air, changing its refractive index $n_a$ by $\Delta n = (n_a-1)\,p/(\rho_0 c_0^2)$, and this change modulates the Fresnel reflectance at the boundary between the fiber, of refractive index $n_f$, and the air. The photodetector output consists of a DC level $V_{\mathrm{DC}}$, proportional to the reflected optical power, and an AC component $V_{\mathrm{AC}}$ proportional to its modulation, with~\cite{Hoshi2022ICA}
\begin{equation}
  \frac{V_{\mathrm{AC}}}{V_{\mathrm{DC}}} \simeq
  \frac{4 n_f (n_a-1)}{(n_f-n_a)(n_f+n_a)\,\rho_0 c_0^2}\,p .
  \label{eq:fiber_physics}
\end{equation}
The sound pressure was therefore obtained as
\begin{equation}
  p = C\,\frac{V_{\mathrm{AC}}}{V_{\mathrm{DC}}},
  \qquad
  C = \frac{(n_f^2-n_a^2)\,\rho_0 c_0^2}{4 n_f (n_a-1)} = 1.06\times10^{8}\,\mathrm{Pa},
  \label{eq:fiber}
\end{equation}
where $V_{\mathrm{AC}}$ is the RMS amplitude of the acoustic component obtained as described in Sec.~S6 in Ref.~\cite{SM} and $V_{\mathrm{DC}}$ is the mean output voltage of the same record. Because Eq.~(\ref{eq:fiber}) uses the ratio of the AC and DC components, it is independent of the optical power, the fiber loss and the detector gain. Hoshi and O-oka previously demonstrated that pressures obtained this way at 40\,kHz agree with those of a calibrated reference microphone to within 1.3\,dB from about 140 to 160\,dB, and that the response is omnidirectional to within 1.0\,dB~\cite{Hoshi2022ICA}. The fiber tip was placed at the pressure peak of the phase-calibrated array and held there for the entirety of voltage sweep (Sec.~S5 in Ref.~\cite{SM}).

The supply voltage was stepped down from 18 to 6\,V in 1\,V steps, and this sweep was repeated five times, with the array and the power supply switched off for a 5\,min rest between sweeps (Sec.~S7 in Ref.~\cite{SM}). At each voltage of a sweep, five pairs of 20\,ms records were taken, the two records of a pair with opposite drive polarity. Combining the two records should cancel the electrical interferences, without introducing change in the measured amplitude at the fiber tip (Sec.~S6 in Ref.~\cite{SM}). The microphone signal and the sync signal of the array were recorded on two channels of a USB oscilloscope (Handyscope HS5, TiePie engineering) at 16-bit resolution and 6.25\,MS/s (Sec.~S4 in Ref.~\cite{SM}), and the amplitudes of the fundamental and of the harmonics were extracted with a wavelet transform locked to the sync signal (see Sec.~S6 in Ref.~\cite{SM}). The pressure at each voltage of a sweep is the average over its five pairs, and values are reported as the mean $\pm$ sample standard deviation over the five sweeps. The harmonic content is summarized by the total harmonic distortion up to order $N$, $\mathrm{THD}_N = \big(\sum_{n=2}^{N} p_n^2\big)^{1/2}/p_1$, where $p_n$ is the RMS amplitude of harmonic $n$. The electrical input power to the array was calculated from the voltage and the current read back from the supply (Sec.~S4 in Ref.~\cite{SM}). The output of single transducers was measured with the B\&K 20\,mm in front of the transducer from 6 to 18\,V (Sec.~S7 in Ref.~\cite{SM}).

The linear field was computed in free field from the 6400 element positions, with each element modeled as a point source with the directivity of the transducer data sheet~\cite{Murata2017} (Sec.~S8 and Fig.~S2 in Ref.~\cite{SM}) and a source strength of $A=0.179$\,Pa\,m\,V$^{-1}$ (peak) per supply volt~\cite{Stone2026}.

\begin{figure}[b]
  \centering
  \includegraphics[width=8.6cm]{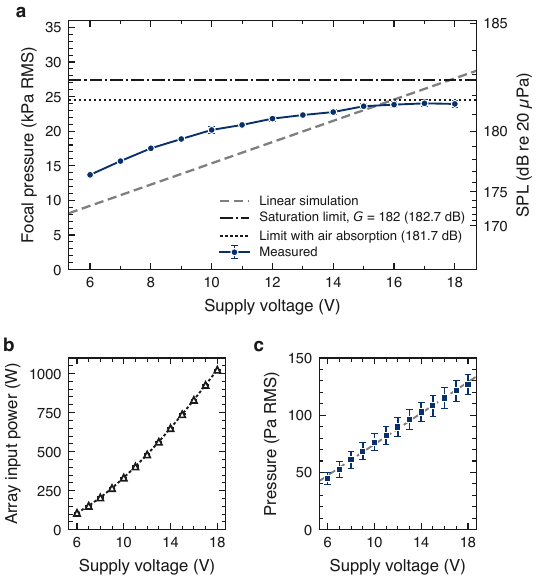}
  \caption{Acoustic saturation of the focal pressure. (a) RMS pressure of the 40\,kHz fundamental at the focus as a function of the supply voltage, with the SPL on the right axis; mean $\pm$ SD over the five sweeps. Dashed line: linear free-field simulation, not fitted to the data. Dash-dotted line: saturation pressure of the fundamental, Eq.~(\ref{eq:p1sat}), with $G=182$ and $d=285$\,mm (182.7\,dB). Dotted line: the same saturation pressure with air absorption (181.7\,dB). (b) Electrical input power of the array measured at the power supply; mean $\pm$ SD over the five sweeps. (c) RMS pressure of a single transducer driven alone, measured with the B\&K 20\,mm in front of it; mean $\pm$ SD over five transducers. Dashed line: least-squares line fitted to the mean.}
  \label{fig:pressure}
\end{figure}
The saturation pressure at the focus was estimated with the model of Naugolnykh and Romanenko for focused sources~\cite{naugolnykh1959amplification}, in the form given by Duck~\cite{Duck1999}. A plane wave in a medium with coefficient of nonlinearity $\beta$ that steepens into a sawtooth over a distance $d$ reaches a peak saturation pressure $\rho_0 c_0^3/(2\beta f d)$, independent of the source amplitude, and focusing raises it by $G/\ln G$, where $G$ is the focusing gain. For the RMS pressure of the fundamental of the sawtooth, this gives (Sec.~S9 in Ref.~\cite{SM})
\begin{equation}
  p_{1,\mathrm{sat}} = \frac{\rho_0 c_0^3}{\sqrt{2}\,\pi\beta f d}\,\frac{G}{\ln G}.
  \label{eq:p1sat}
\end{equation}
The array is a faceted trough of discrete elements rather than a spherical bowl. Following Duck~\cite{Duck1999} and Bacon~\cite{Bacon1984}, we approximated its gain from the source area $A_{\mathrm{src}}$ and the focal area $A_{\mathrm{focus}}$,
\begin{equation}
  G = \sqrt{\frac{A_{\mathrm{src}}}{A_{\mathrm{focus}}}} ,
  \label{eq:G}
\end{equation}
with $A_{\mathrm{src}} = 6400\,\Delta^2 = 0.706$\,m$^2$, where $\Delta = 10.5$\,mm is the element pitch, and $A_{\mathrm{focus}} = 21.3$\,mm$^2$, the area of the $-6$\,dB focal spot of the linear model on the focal plane (Sec.~S10 and Fig.~S3 in Ref.~\cite{SM}). This gives $G = 182$. With $d$ equal to the focal distance $F=285$\,mm, $f=40$\,kHz, $c_0=341$\,m\,s$^{-1}$, $\rho_0=1.2$\,kg\,m$^{-3}$ and $\beta=1.2$, Eq.~(\ref{eq:p1sat}) gives $p_{1,\mathrm{sat}}=27.4$\,kPa RMS (182.7\,dB). Air absorption lowers this saturation pressure. Following Malkin et~al.~\cite{Malkin2023}, each harmonic of the sawtooth was attenuated over $d$ by the absorption of air at its own frequency~\cite{ISO9613-1}, which for 20\,$^\circ$C and 50\,\% relative humidity gives $p_{1,\mathrm{sat}}^{\mathrm{loss}}=24.4$\,kPa RMS (181.7\,dB) (Sec.~S9 in Ref.~\cite{SM}).

\textit{Results}---Figure~\ref{fig:pressure}(a) shows the focal pressure as a function of the supply voltage. The five sweeps agreed closely: at every voltage their standard deviation was 1.21--2.71\,\% of the mean. There is an offset between the experiment and the linear simulation: the simulation underestimates the pressure at low voltages and exceeds the measurements above 16\,V. Linear simulation further predicts a focal pressure that doubles from 9.21\,kPa at 6\,V to 18.4\,kPa at 12\,V and reaches 27.6\,kPa at 18\,V. The measured pressure rose only from 13.7 to 21.8\,kPa between 6 and 12\,V, and to 23.9\,kPa at 18\,V. We consider the focal pressure to have plateaued from 15\,V: between 15 and 18\,V the mean stayed between 23.6 and 24.0\,kPa, each 1\,V step changed it by less than its standard deviation over the five sweeps, and it grew by 0.122\,dB in total, against 1.58\,dB for linear scaling. It reached its highest value, $24.0\pm0.5$\,kPa (181.6\,dB), at 17\,V.

The plateau coincides with the saturation pressure derived in Methods, which was computed from the array geometry without reference to the measurements. The highest mean focal pressure lies 1.14\,dB (12.3\,\%) below the lossless saturation pressure and 0.153\,dB (1.75\,\%) below the saturation pressure with air absorption.

The plateau could arise in the electronics that drive the array, in the transducers that convert the drive into sound, or in the propagation of the sound to the focus. Within these measurements, the first two showed no limit. The electrical input power rose at every voltage step, to $1020\pm2$\,W at 18\,V [Fig.~\ref{fig:pressure}(b)], and the mean output of five single transducers, each measured with the B\&K 20\,mm in front of it, rose at every voltage step, 2.83-fold from 6 to 18\,V, within 5.56\,\% of a least-squares line [Fig.~\ref{fig:pressure}(c)]. Linear propagation cannot produce a plateau either: in the linear simulation, the focal pressure grows in proportion to the supply voltage [Fig.~\ref{fig:pressure}(a)]. The plateau therefore indicates nonlinear propagation from the array to the focus.

\begin{figure}[b]
  \centering
  \includegraphics[width=8.6cm]{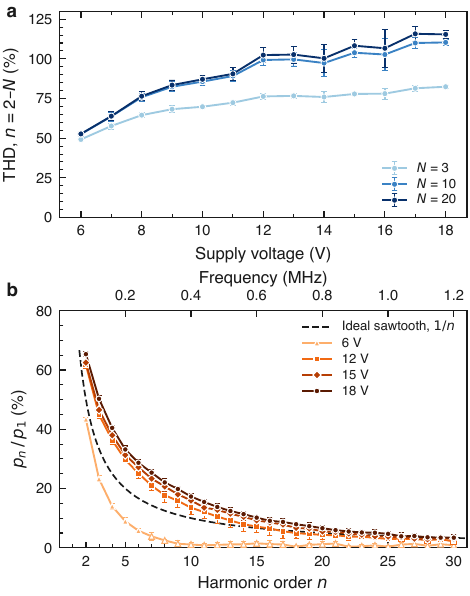}
  \caption{Harmonic content of the focal pressure. (a) Total harmonic distortion THD$_N$ (defined in Methods), for $N=3$, 10 and 20, as a function of the supply voltage; mean $\pm$ SD over the five sweeps. (b) Spectra at 6, 12, 15 and 18\,V: amplitude of harmonic $n$ relative to the fundamental, $p_n/p_1$, for $n=2$--30 (top axis: frequency); mean $\pm$ SD over the five sweeps. Hollow markers: mean per-pair signal-to-noise ratio below 3 (Sec.~S6 in Ref.~\cite{SM}). Dashed line: the $1/n$ spectrum of an ideal sawtooth. The frequency response of the optical fiber microphone is not corrected.}
  \label{fig:harmonics}
\end{figure}

Figure~\ref{fig:harmonics} shows the harmonic content of the focal pressure. At high drive the spectrum extends to high orders, and THD$_N$ depends on the cut-off $N$: at 18\,V it was 82.4\,\% for $N=3$, 110\,\% for $N=10$, 115\,\% for $N=20$. Raising $N$ above 20 adds less than one percentage point, and we quote THD$_{20}$ in the following. The waveform at the focus was already strongly distorted at 6\,V, with THD$_{20} = 52.7\pm1.2$\,\%. The distortion increased with the supply voltage over the whole sweep, steeply up to 12\,V and more slowly above: THD$_{20}$ rose by 49.7 percentage points between 6 and 12\,V and by 13.0 points between 12 and 18\,V, reaching $115\pm3$\,\% at 18\,V. From 9\,V upward it exceeded the value of an ideal sawtooth (77.2\,\%).

The harmonics kept rising relative to the fundamental while the fundamental leveled off [Fig.~\ref{fig:harmonics}(b)]. Between 15 and 18\,V, where the fundamental rose only from 23.6 to 23.9\,kPa, the second harmonic rose from 62.5 to 65.3\,\% of the fundamental and the root-sum-square of the harmonics $n = 2$--30 rose from 25.7 to 27.8\,kPa.

\begin{figure}[tb]
  \centering
  \includegraphics[width=8.6cm]{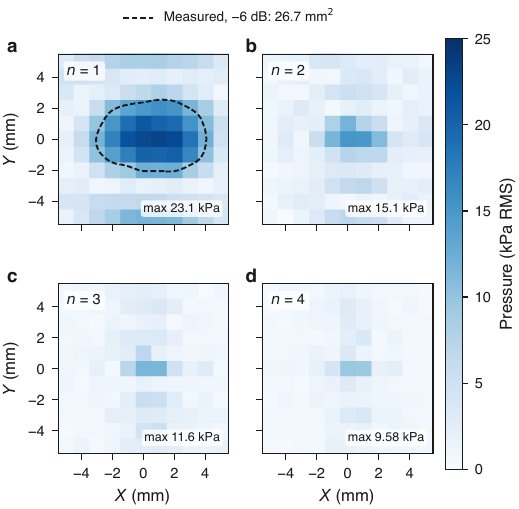}
  \caption{Pressure maps of the focal region at 18\,V: (a) fundamental ($n=1$) and (b)--(d) harmonics $n=2$--4, RMS, on one color scale. Each cell is one measured point of the $11\times11$ grid with 1\,mm spacing in the stage $X$--$Y$ plane, centered on the measurement position of the voltage sweep. In (a), dashed line: $-6$\,dB contour of the measured spot after cubic interpolation (26.7\,mm$^2$). The 1\,mm step under-samples the narrow $n=3$ and 4 spots.}
  \label{fig:areascan}
\end{figure}

\textit{Discussion}---The spectrum approached the sawtooth form as the drive increased [Fig.~\ref{fig:harmonics}(b)]: at 6\,V it fell off much faster than $1/n$, and at 12 and 18\,V it lay close to or above $1/n$. At 18\,V, the amplitudes of the harmonics relative to the fundamental decayed approximately as $n^{-1.17}$ over $n=2$--30. 

To see how the focal field as a whole looks under acoustic saturation, we mapped the focal region at 18\,V with the optical fiber microphone (Fig.~\ref{fig:areascan}; Sec.~S7 in Ref.~\cite{SM}). The fundamental [Fig.~\ref{fig:areascan}(a)] forms a single main lobe that is elongated along $X$, as in the simulated linear spot (Fig.~S3 in Ref.~\cite{SM}). Along $Y$, the pressure falls to a minimum on each side of the main lobe and rises again toward the edges of the scan, as in the simulation [Fig.~S3(c) in Ref.~\cite{SM}]. 

The measured spot is broader than the simulated linear spot. Its $-6$\,dB area is 26.7\,mm$^2$, 25.2\,\% larger than the 21.3\,mm$^2$ of the simulated spot (Fig.~S3 in Ref.~\cite{SM}), and its widths along $X$ and $Y$, 7.15 and 4.65\,mm, exceed the simulated 6.10 and 4.30\,mm.
The harmonics [Fig.~\ref{fig:areascan}(b)--(d)] peak at the center of the map with 15.1, 11.6 and 9.58\,kPa for $n=2$, 3 and 4, and are concentrated in spots narrower than that of the fundamental. Andrade et~al.\ have previously demonstrated occurrences of higher harmonics in a single-axis levitator, and suggested higher harmonics as a possible cause of the instability of levitated particles at high pressure amplitude~\cite{Andrade2014a}. We attempted to levitate 1-2 mm expanded polystyrene (EPS) particles at the center of the 18V traps, but the trapping was unstable, possibly because of these harmonics and of acoustic streaming. These results indicate that, once saturation is substantial, the field at a trap is no longer the linear field assumed in conventional acoustic traps~\cite{Marzo2015}. Trap design in this regime therefore needs to account for the harmonics and the acoustic streaming. 

In summary, we observed acoustic saturation at the focus of a 6400-element, 40\,kHz phased array in air. From a supply voltage of 15\,V upward, the RMS pressure of the fundamental at the focus leveled off at $24.0\pm0.5$\,kPa (181.6\,dB), in agreement with a simple model. This is the first experimental observation of fundamental-frequency focal-pressure saturation in a midair ultrasonic phased array. Our model treats the array as a single focused source. To improve the level of agreement with the experiments, a nonlinear model of the full array is required; our openly available measurements, including the harmonics at the focus, provide a benchmark for this~\cite{OpenData2026}. Most midair arrays use the same 40\,kHz, 10\,mm parking sensors on $16\times16$ boards; their saturation pressure depends on the array geometry, the focusing gain and the propagation distance, but nonlinear propagation can limit their focal pressure in the same way. The limit can be a ceiling for conventional acoustophoresis, but opens a new avenue for nonlinear acoustophoresis that exploit the generated higher harmonics. 

\textit{Acknowledgments}---This work was supported by Japan Science and Technology Agency (JST) as part of Adopting Sustainable Partnerships for Innovative Research Ecosystem (ASPIRE), Grant Number JPMJAP2330. We thank Murata Manufacturing Co., Ltd. for providing the transducers used in the experiments. Claude Code (Anthropic) with the Claude Opus 5.5 model was used to write the analysis code, which the authors ran on the raw data, and to draft and revise the text of the manuscript and the Supplemental Material. OpenAI Codex was used to write the instrument control code for the experiments. The authors directed and verified this work as described in Sec.~S11 in Ref.~\cite{SM}, and take full responsibility for the content.

\textit{Conflict of interest}---T.H.\ and Y.O.\ are affiliated with Pixie Dust Technologies, Inc., which manufactures the optical fiber microphone used in this work. R.H., S.S.\ and D.M.P.\ are affiliated with Acoustofab Ltd (London, UK), which sells and provides consulting on the OpenMPD platform used to drive the array. The other authors declare no conflict of interest.

\textit{Data availability}---The data that support the findings of this Letter are openly available~\cite{OpenData2026}.

\bibliography{references}

\clearpage
\onecolumngrid
\setcounter{section}{0}
\setcounter{figure}{0}
\setcounter{table}{0}
\setcounter{equation}{0}
\renewcommand{\thesection}{S\arabic{section}}
\renewcommand{\thefigure}{S\arabic{figure}}
\renewcommand{\thetable}{S\arabic{table}}
\renewcommand{\theequation}{S\arabic{equation}}
\begin{center}
\textbf{\large Supplemental Material for ``First Observation of Acoustic Saturation in a Midair Ultrasonic Phased Array''}
\end{center}
\suppressfloats[t]

\section{Previously reported focal pressures}
\label{sec:s_records}

This section supports Table~I of the main text, which lists the highest focal pressures previously measured in air. The studies used different sensors and reported different quantities. Ito~\cite{Ito2015} measured the focus of a vibrating plate with paraboloid reflectors at 20\,kHz with a GRAS 40DP condenser microphone. Suzuki et~al.~\cite{Suzuki2021} measured 150\,mm from a 2241-element array of nine tiled modules with a B\&K 4138 condenser microphone rated to 168\,dB, fitted with a silicone cover to extend its range and calibrated at low pressure, and reported the RMS pressure. Hoshi and Ooka~\cite{Hoshi2022} reported the fundamental at the focus of a 271-element array, measured with an optical fiber microphone of the type used in this work. Malkin et~al.~\cite{Malkin2023} reported the peak focal pressure of a 256-element array. This work reports the RMS pressure of the fundamental alone. The 24.0\,kPa measured here still exceeds all of them, regardless of whether it was peak-to-peak measurement, or RMS pressure.

\section{Experimental setup}
\label{sec:s_setup}

\begin{figure}[tb]
  \centering
  \includegraphics[width=\linewidth]{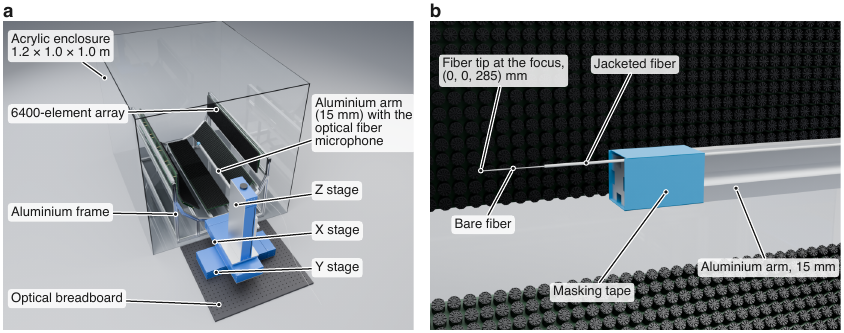}
  \caption{Experimental setup, rendered from a three-dimensional model. (a) Overview: the 6400-element array on its aluminum frame inside the acrylic enclosure ($1.2\times1.0\times1.0$\,m), and the three linear stages on an optical breadboard, which carry the aluminum arm with the optical fiber microphone. (b) Close-up of the end of the arm: the fiber is taped along the 15\,mm arm, and the tip of the bare fiber lies at the focus, $(0,0,285)$\,mm. The array geometry, the stage dimensions, the arm section, the enclosure size and the focus are to scale; the frame layout, the driver boards and the fiber routing are schematic.}
  \label{fig:s_setup}
\end{figure}

Figure~\ref{fig:s_setup} shows the representative experimental setup described in the Methods of the main text, rendered from a three-dimensional model in which the array geometry, the dimensions of the stages, the section of the arm, the size of the enclosure and the position of the focus are to scale. The layout of the frame, the driver boards and the routing of the fiber are schematic.

The 6400-element array stands on a frame of aluminum extrusions, with a driver board behind every panel, inside an acrylic enclosure of 1.2\,m ($x$) $\times$ 1.0\,m ($y$) $\times$ 1.0\,m ($z$) that is open on the side facing the positioning stage [Fig.~\ref{fig:s_setup}(a)]. The acrylic casing was introduced for the purpose of health and safety. 

The optical fiber microphone (OF-MC-01, Pixie Dust Technologies) uses a single-mode fiber 0.9\,mm in diameter including the coating, with about 10\,mm of bare fiber, 0.125\,mm in diameter, exposed at the tip, and is illuminated by an amplified spontaneous emission (ASE) light source (20\,mW, 1530--1560\,nm)~\cite{Hoshi2022ICA}. It was positioned with three motorized linear stages (Ossila), each $470\times170\times70$\,mm with 200\,mm travel. A 15\,mm square aluminum arm is fixed along the $Z$ carriage and reaches into the enclosure along $-x$. The optical fiber lies along one top edge of the arm and is held by masking tape wrapped round the end of the arm. It extends beyond the arm with its tip at the focus, $(0,0,285)$\,mm [Fig.~\ref{fig:s_setup}(b)].

\section{Array geometry}
\label{sec:s_geometry}

Table~\ref{tab:s_geometry} gives the placement of the five board rows. Within each row the boards sit side by side along $x$ at a 168\,mm pitch, and every row spans 840\,mm. The floor row lies flat ($z=0$) and faces upward. The two slope rows are tilted by $\pm45^\circ$, with their centers at $y=\pm196.5$\,mm and $z=80.5$\,mm. The two side-wall rows are vertical ($\pm90^\circ$), with their centers at $y=\pm277.5$\,mm and $z=285$\,mm, facing each other across the trough. The origin of the coordinate system is the center of the middle board of the floor row, and every row faces the focus at $(0,0,285)$\,mm.

\begin{table}[tb]
  \centering
  \caption{Placement of the five board rows. Each row holds five boards at $x = -336, -168, 0, 168$ and $336$\,mm. $d$ is the distance from the board center (at $x=0$) to the focus at $(0,0,285)$\,mm.}
  \label{tab:s_geometry}
  \begin{tabular}{lrrrr}
    \hline
    Row & $y$ (mm) & $z$ (mm) & Tilt about $x$ & $d$ (mm) \\
    \hline
    Side wall ($+y$) & $+277.5$ & 285.0 & $+90^\circ$ & 277.5 \\
    Slope ($+y$)     & $+196.5$ &  80.5 & $+45^\circ$ & 283.6 \\
    Floor            &     0.0  &   0.0 &    $0^\circ$ & 285.0 \\
    Slope ($-y$)     & $-196.5$ &  80.5 & $-45^\circ$ & 283.6 \\
    Side wall ($-y$) & $-277.5$ & 285.0 & $-90^\circ$ & 277.5 \\
    \hline
  \end{tabular}
\end{table}

\section{Drive and acquisition}
\label{sec:s_drive}

Each board is driven by the OpenMPD platform; details of the on-board electronics are given in Ref.~\cite{montano2023openmpd}. Each transducer is driven by a square wave whose phase is set with 128 levels ($\pi/64$ resolution) and whose amplitude is set by the duty cycle. All measurements used full amplitude. The focusing phase of element $i$ was computed on the host as
\begin{equation}
  \phi_i = -k\left(|\mathbf{r}_F-\mathbf{r}_i| - |\mathbf{r}_F|\right) ,
  \label{eq:phase}
\end{equation}
where $\mathbf{r}_i$ is the position of the element, $\mathbf{r}_F$ that of the focus and $k=2\pi f/c_0$ the wavenumber with a speed of sound of $c_0=341$\,m\,s$^{-1}$. The term $|\mathbf{r}_F|$ is common to all elements and sets only the overall phase. The per-element phase offsets from the calibration described in Sec.~\ref{sec:s_calibration} were added to these phases, which were then quantized to the 128 levels.

The 25 boards are synchronized by designating one board (the middle board of the floor row, at the origin of the array coordinates) as the primary and the other 24 as secondaries, which follow the timing of the primary as described in Ref.~\cite{montano2023openmpd}. Each board has its own USB-C connection to the host PC, and phase and amplitude updates are sent to the boards independently over these links.

The host PC (Intel Xeon w5-3425, 12 cores/24 threads, 16\,GB DDR5-4800; NVIDIA GeForce RTX~4090) runs Linux. It provides 32 USB-C ports through four 8-port PCIe cards (Allegro Pro USB-C 8-Port PCIe, Sonnet Technologies), of which 25 are used, one per board. All boards are powered by a single DC power supply (PWR1201ML, Kikusui; up to 84\,V and 63\,A). Its output voltage and current were read back over SCPI after every recording. The array also outputs a sync signal locked to the drive. The sync signal (channel~1) and the microphone signal (channel~2) were recorded with a USB oscilloscope (Handyscope HS5, TiePie engineering), DC-coupled, at 16-bit resolution and 6.25\,MS/s, in records of 20\,ms (125\,000 samples).

\section{Calibration and positioning}
\label{sec:s_calibration}

The sensitivity of the B\&K, 1.11\,mV/Pa, was measured with a 94\,dB, 1\,kHz acoustic calibrator (five 2\,s recordings) while the array was switched off. To place the B\&K at the focus, only the central floor board (256 elements) was driven, at 6\,V and full amplitude and without phase calibration, with a focus at $(0,0,285)$\,mm. The B\&K was moved to the pressure peak by a coordinate search: line scans along each stage axis over $\pm4$\,mm in 1\,mm steps (two passes), followed by a local search refined to 0.25\,mm.

With the B\&K fixed at this position, the phase of each of the 6400 transducers was calibrated individually at 6\,V. Each element was driven alone, and the microphone and sync signals were recorded for 8\,ms at 1\,MS/s. The phase of the 40\,kHz component of the microphone signal relative to the sync signal was compared with the phase expected from the path length between the element and the point $(0,0,285)$\,mm, and the difference, taken relative to a common reference element, gave the phase offset of that element. All 6400 elements returned valid measurements.

The B\&K was then replaced by the optical fiber microphone, placed by hand near the same position. The phase-calibrated array was driven at 10\,V and full amplitude with the focus at $(0,0,285)$\,mm, and the fiber tip was moved to the pressure peak with the same search. The stage was then held fixed for the entire voltage sweep.

\section{Signal analysis}
\label{sec:s_pairs}

This section gives the details of the signal analysis summarized in the Methods of the main text. Each record was analyzed with a single-scale analytic Morlet wavelet transform. The drive frequency $f_0$ was found from the sync signal of each record (peak of its Hann-windowed spectrum, refined by parabolic interpolation), and harmonic $n$ of the microphone signal was analyzed at $nf_0$ with a Gaussian spectral window of standard deviation $\sigma_f=500$\,Hz, which corresponds to $\sigma_t=1/(2\pi\sigma_f)=0.318$\,ms. The first and last 1.91\,ms ($6\sigma_t$) of each coefficient series were discarded, leaving 16.2\,ms. The coefficient of harmonic $n$ was multiplied by $e^{-\mathrm{i}n\varphi_s(t)}$, where $\varphi_s$ is the phase of the sync-signal coefficient, which locks the analysis to the drive, converted to RMS pressure with the constant of the optical fiber microphone using the DC level of the record, and averaged over the record.

The two records of a pair differ only in the drive polarity: for the second record, the drive of every element was shifted by half a period. This leaves the amplitude of the sound at the focus unchanged but delays its arrival by half a period of the fundamental, whereas electrical crosstalk from the drive electronics, which is locked to the sync signal, keeps its phase. The half-period delay reverses the sign of the fundamental and of the other odd harmonics, but not of the even harmonics. With $L_{n,j}^{(0)}$ and $L_{n,j}^{(\pi)}$ the amplitudes of harmonic $n$ in the two records of pair $j$, the acoustic amplitude of the pair is
\begin{equation}
  |A_{n,j}| = \tfrac{1}{2}\left|L_{n,j}^{(0)} + (-1)^n L_{n,j}^{(\pi)}\right| .
  \label{eq:s_pair}
\end{equation}
For the five pairs, the drive of every element was further shifted by a common phase of 0, 13, 26, 38 and 51 levels of $\pi/64$, which leaves $|A_{n,j}|$ unchanged. At each voltage of each sweep, the five pairs were then averaged. The fundamental is the mean of their magnitudes, $p_1=\langle|A_{1,j}|\rangle_j$. For the harmonics, $n=2,\ldots,30$ (up to 1.2\,MHz, below the Nyquist frequency of 3.125\,MHz), the power was taken as the mean over the pairs of $|A_{n,j}|^2$, minus the noise power of the record mean, which was estimated from the variance of the means of eight 2.02\,ms blocks of the record, and its square root is the RMS amplitude $p_n$ used in the main text. Each value was then averaged over the five sweeps.

\section{Measurement procedures}
\label{sec:s_procedures}

The voltage sweep and the area scan of the array were made on one day; the single transducers of Fig.~2(c) of the main text were measured on a separate day. Each sweep of the supply voltage lasted about 80\,s. The array was switched on for each record and switched off after it; the first record after a voltage change was taken 3\,s after switch-on, and the others after 0.100\,s. No record was repeated or rejected. The electrical input power at each voltage is the mean over its 10 records of the product of the supply voltage and current (Sec.~\ref{sec:s_drive}).

The output of single transducers was measured with the B\&K on a single $16\times16$ board operated on its own and powered by a separate DC power supply (PWR401L, Kikusui). Five transducers in a line along one edge of the board, 10.5\,mm apart, were measured in turn, each driven alone at full amplitude and without phase calibration. For each transducer, the B\&K was placed by hand 20\,mm in front of the element, on its axis. The supply voltage was stepped up from 6 to 18\,V in 1\,V steps, three times in succession without a rest, and at each voltage one record was taken 3\,s after the element was switched on, with the same oscilloscope, resolution, sampling rate and record length as in Sec.~\ref{sec:s_drive}. Each record was analyzed at $f_0$ with the same sync-locked wavelet and converted to pressure with the B\&K sensitivity, 1.10\,mV/Pa, measured on that day with the same calibrator. The output of a transducer at a voltage is the mean over its three records, and Fig.~2(c) of the main text shows the mean and the standard deviation of these outputs over the five transducers. The standard deviation is 6.94--13.4\,\% of the mean.

The focal spot at 18\,V was mapped with the optical fiber microphone on an $11\times11$ grid with 1\,mm spacing ($\pm5$\,mm) in the stage $X$--$Y$ plane through the peak position of the voltage sweep, while the array kept its focus at $(0,0,285)$\,mm. The grid was scanned row by row along $X$, in alternating directions. The stage moved while the array was off and then settled for 1\,s. At each point, five opposite-polarity pairs were recorded as in the voltage sweep. The array was switched on for each record; the first record was taken 1\,s after switch-on, and the others 0.1\,s after. After each row except the last, the array and the power supply were switched off for a 5\,min rest. Each point was analyzed in the same way as a point of the voltage sweep, and the $-6$\,dB area of the measured spot was obtained after cubic interpolation of the map to a 0.05\,mm grid.

\section{Element directivity}
\label{sec:s_directivity}

\begin{figure}[tb]
  \centering
  \includegraphics[width=0.6\linewidth]{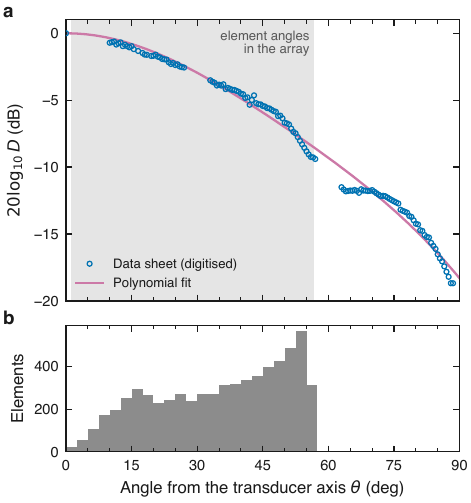}
  \caption{Element directivity of the linear model. (a) Relative level $20\log_{10}D$ against the angle $\theta$ from the transducer axis: points digitized from the directivity plot of the MA40S4S data sheet (circles) and the polynomial fit of Eq.~(\ref{eq:s_directivity}) (line). Shaded band: range of the angles $\theta_i$ at which the elements of the array see the focus. (b) Distribution of $\theta_i$ over the 6400 elements, in 2.5$^\circ$ bins.}
  \label{fig:s_directivity}
\end{figure}

The linear model of the Methods of the main text treats each element as a point source whose pressure varies with the angle $\theta$ from its axis as $D(\theta)$, equal to 1 on the axis. $D$ was taken from the directivity plot of the MA40S4S data sheet cited in the main text, digitized at 134 points between 0 and 88.5$^\circ$, and fitted by least squares with
\begin{equation}
  20\log_{10}D(\theta) = c_1u + c_2u^2 + c_3u^3, \qquad u = 1-\cos\theta,
  \label{eq:s_directivity}
\end{equation}
which gives 0\,dB on the axis by construction. The fit gives $c_1=-23.9$, $c_2=15.7$ and $c_3=-10.0$\,dB and deviates from the points by 0.533\,dB RMS and by at most 1.54\,dB, at 64$^\circ$; up to 60$^\circ$ the deviations are 0.393\,dB RMS and 0.878\,dB at most [Fig.~\ref{fig:s_directivity}(a)]. $D$ is 0.712 at 30$^\circ$, 0.343 at 60$^\circ$ and 0.121 at 90$^\circ$, and is set to zero behind the element. The elements of the array see the focus at angles between 1.06 and 56.7$^\circ$, with a median of 37.5$^\circ$ [Fig.~\ref{fig:s_directivity}(b)], where $D$ lies between 0.375 and 1.00, with a mean of 0.642.

\section{Saturation pressure}
\label{sec:s_saturation}

This section gives the steps behind Eq.~(3) of the main text and its correction for air absorption. The plane-wave saturation pressure $\rho_0 c_0^3/(2\beta f d)$, raised by the focusing gain $G/\ln G$, is the peak saturation pressure $p_{\mathrm{sat,f}}$ of the focused sawtooth. The optical fiber microphone was used to measure the fundamental, whose amplitude for a sawtooth is $2/\pi$ times the peak, and its RMS saturation pressure is therefore
\begin{equation}
  p_{1,\mathrm{sat}} = \frac{2}{\pi}\,\frac{p_{\mathrm{sat,f}}}{\sqrt{2}}
  = \frac{\rho_0 c_0^3}{\sqrt{2}\,\pi\beta f d}\,\frac{G}{\ln G},
  \label{eq:s_p1sat}
\end{equation}
which is Eq.~(3) of the main text. With the values given there, the plane-wave saturation pressure is 1.74\,kPa, and $G/\ln G = 35.0$ raises it to $p_{\mathrm{sat,f}}=60.8$\,kPa. The distance $d$ was taken as the focal distance, $d=F=285$\,mm, since the board centers all lie 277.5--285.0\,mm from the focus (Table~\ref{tab:s_geometry} in Sec.~\ref{sec:s_geometry}). The focal area $A_{\mathrm{focus}}$ that sets $G$ (Sec.~\ref{sec:s_field}) changes by 0.199\,\% when the grid step of the simulation is halved to 0.05\,mm.

For the correction for air absorption, each harmonic of the sawtooth was attenuated over $d$ by the absorption of air at its own frequency,
\begin{align}
  p_{1,\mathrm{sat}}^{\mathrm{loss}} &= \alpha_{\mathrm{saw}}\,p_{1,\mathrm{sat}}, \nonumber\\
  \alpha_{\mathrm{saw}} &= \left[\sum_{n=1}^{N}\left(\frac{\sqrt{6}}{n\pi}\,10^{-\alpha_{\mathrm{dB}}(nf)\,d/20}\right)^{2}\right]^{1/2},
  \label{eq:s_psat_loss}
\end{align}
where $\alpha_{\mathrm{dB}}(nf)$ is the pure-tone absorption of air in dB\,m$^{-1}$ at the frequency of the $n$th harmonic~\cite{ISO9613-1} and $\sqrt{6}/(n\pi)$ is the RMS amplitude of the $n$th harmonic of a sawtooth relative to the RMS of the whole wave. For the conditions of the main text, the absorption at 40\,kHz is 1.32\,dB\,m$^{-1}$, and $N=100$ harmonics give $\alpha_{\mathrm{saw}}=0.893$ ($-0.984$\,dB over $d$).

\section{Simulated focal spot}
\label{sec:s_field}

\begin{figure}[tb]
  \centering
  \includegraphics[width=\linewidth]{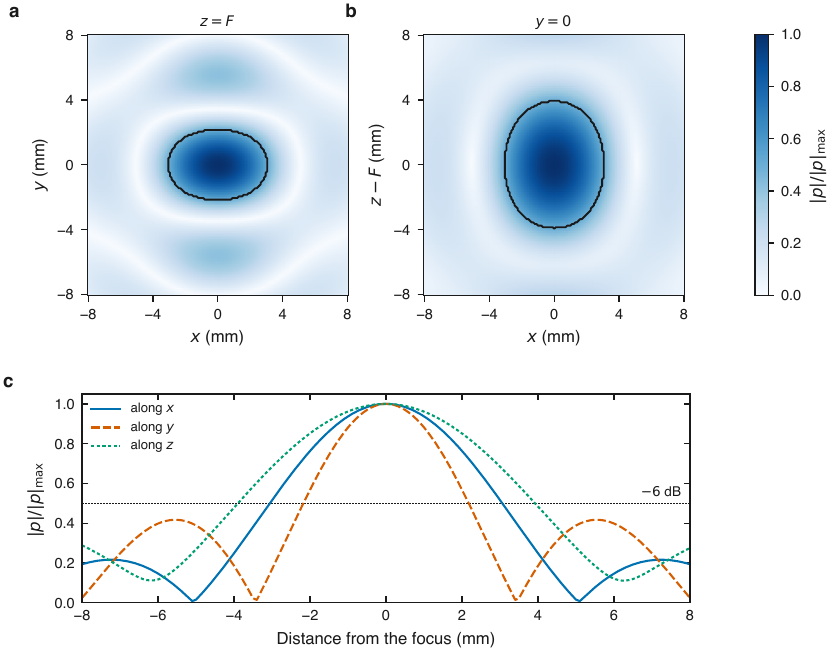}
  \caption{Simulated linear pressure field of the array around the focus, from which the focal area $A_{\mathrm{focus}}$ of the saturation pressure is taken; $|p|/|p|_{\max}$ on a 0.1\,mm grid. (a) Focal plane $z=F=285$\,mm; black line: boundary of the connected region around the peak where $|p|\ge|p|_{\max}/2$ ($-6$\,dB), whose area is $A_{\mathrm{focus}}$. (b) Plane $y=0$ through the focus; black line: the same $-6$\,dB boundary in this plane. (c) Profiles through the peak along $x$, $y$ and $z$; dotted line: $-6$\,dB.}
  \label{fig:s_field}
\end{figure}

Figure~\ref{fig:s_field} shows the linear pressure field of the array around the focus, computed with the free-field model of the Methods of the main text on a 0.1\,mm grid over $\pm8$\,mm, on the focal plane $z=F$ [Fig.~\ref{fig:s_field}(a)] and on the plane $y=0$ through the focus [Fig.~\ref{fig:s_field}(b)]. The focal area $A_{\mathrm{focus}}$ is the area of the connected region around the peak on the focal plane where the pressure is at least half its maximum: 21.3\,mm$^2$, with widths of 6.10\,mm along $x$ and 4.30\,mm along $y$. 

\section{Use of AI tools}
\label{sec:s_ai}

This section gives the details of the use of AI tools stated in the Acknowledgments of the main text. Claude Code (Anthropic), an AI coding assistant, was used with the Claude Opus 5.5 model. It wrote the Python code that analyzes the raw records (the sync-locked wavelet analysis of Sec.~\ref{sec:s_pairs}, the linear field of the array and the saturation pressure of Sec.~\ref{sec:s_saturation}) and plots the figures, and it ran this code on the raw data. The code reads only the raw records and the array geometry, and one script per section of the paper prints every number quoted in that section; the numbers in the text were taken from this output and not computed by hand. The figures are plots of the measured and simulated data produced by this code; no image was generated by an AI tool.

The authors specified each step of the analysis, reviewed the code, and checked its results. Claude Code also drafted and revised the text of the manuscript and of this Supplemental Material from the authors' written instructions and inline review comments; the authors reviewed and edited all text. Cited references were checked against their published records. OpenAI Codex, an AI coding assistant, was used to write the code that controlled the instruments during the measurements (Sec.~\ref{sec:s_drive}). The code is openly available with the data (see the Data availability statement of the main text), and every number and figure can be regenerated from the raw records with it.

\end{document}